\documentclass[lettersize,journal]{IEEEtran}

\usepackage{amsmath,amsfonts}
\usepackage{amsthm}
\usepackage{algorithm}
\usepackage{array}
\usepackage[caption=false,font=normalsize,labelfont=sf,textfont=sf]{subfig}
\usepackage{textcomp}
\usepackage{stfloats}
\usepackage{url}
\usepackage{verbatim}
\usepackage{graphicx}
\usepackage{cite}
\usepackage{color}
\usepackage{algpseudocode}
\usepackage{booktabs}
\usepackage{multirow}
\usepackage{tabularx}
\usepackage{pifont}
\usepackage{orcidlink}

\newcommand{\cmark}{\ding{51}}
\newcommand{\xmark}{\ding{55}}

\algrenewcommand\algorithmicrequire{\textbf{Input:}}
\algrenewcommand\algorithmicensure{\textbf{Output:}}

\begin{document}


\title{SatToken: Reliability-Aware Token Communication
for LEO Satellite--Ground Collaborative Inference}


\author{
Wei Liu$^{\orcidlink{0009-0004-9391-1256}}$,
\mbox{Guangping Xu$^{\orcidlink{0000-0001-5221-0331}}$,
~\IEEEmembership{Member,~IEEE,}}
\mbox{Yaru Fu$^{\orcidlink{0000-0002-6139-7414}}$,
~\IEEEmembership{Senior Member,~IEEE,}}\\
Xiaoli Gong,
and
\mbox{Kang Liu$^{\orcidlink{0009-0008-1245-0486}}$,
~\IEEEmembership{Student Member,~IEEE}}

\thanks{Corresponding author: Guangping Xu.}

\thanks{Wei Liu, Guangping Xu, and Kang Liu are with
the School of Computer Science and Engineering,
Tianjin University of Technology, Tianjin 300384,
China (e-mail:
lw0529@stud.tjut.edu.cn;
xugp@email.tjut.edu.cn;
heyimleo@stud.tjut.edu.cn).}

\thanks{Yaru Fu is with the Department of Electronic
Engineering and Computer Science, Hong Kong
Metropolitan University, Hong Kong 999077, China
(e-mail: yfu@hkmu.edu.hk).}

\thanks{Xiaoli Gong is with Nankai University,
Tianjin, China
(e-mail: gongxiaoli@nankai.edu.cn).}
}

\maketitle

\begin{abstract}
Low Earth Orbit (LEO) satellite–ground collaborative inference is constrained by limited downlink capacity during satellite contacts. Task-oriented token communication reduces transmission overhead by sending compact representations, but aggressive compression can impair downstream inference. To capture the trade-off between communication cost and output reliability, we formulate a budget-constrained, reliability-aware configuration optimization problem. We propose SatToken, which jointly adapts the token selection ratio and per-token representation ratio to guide this trade-off. At the receiver, an empirically risk-calibrated acceptance gate uses a threshold selected from held-out calibration data to decide whether to report each candidate inference output. Rejected outputs trigger feedback-guided configuration refinement and retransmission, allowing the system to adapt semantic transmission to observed inference outcomes. Experiments on AID and RSVQA-LR show that, compared with an adaptive token communication baseline using the same empirical acceptance and feedback protocol, SatToken reduces cumulative transmission by 80.1\% and
78.5\% on AID and RSVQA-LR, respectively, while achieving accepted-output risks of 9.74\% and 9.66\%, both below the prescribed target of $\beta = 0.1$. These results show that jointly adapting token selection and representation rate can improve communication efficiency while empirically improving the reliability of reported outputs.

\end{abstract}


\section{Introduction}

\IEEEPARstart {L}{ow} Earth Orbit (LEO) satellites have emerged as a promising platform for
remote-sensing tasks such as disaster assessment, maritime surveillance,
and environmental monitoring
~\cite{meoni2024unlocking,zhang2025satellite,li2026enabling}.
Recent advances in onboard computing have enabled satellites to perform
increasingly sophisticated image processing and preliminary inference before
downlink~\cite{denby2019orbital,guo2025realtimeleo}.
Nevertheless, onboard computation, memory, and energy resources remain
limited, particularly for high-resolution remote-sensing imagery and
computationally intensive AI models.
Satellite--ground collaborative inference therefore provides a practical
way to distribute computation between resource-constrained satellites and
more capable ground stations~\cite{zhang2025satellite,li2026enabling,yao2024leoedge}.
However, short contact windows and constrained downlink capacity make the
satellite--ground link a major system bottleneck
~\cite{kodheli2021satellite,sun2025deepspace}.
Under these constraints, transmitting complete high-resolution images can incur substantial communication overhead, even though much of the visual content may be irrelevant to the downstream inference task.

Existing studies have explored various approaches to reducing satellite--ground communication overhead.
Conventional methods employ image compression and deep joint source--channel coding (DJSCC) to reduce transmission requirements while preserving image reconstruction quality~\cite{sun2025deepspace,bourtsoulatze2019deep,kurka2020deepjsccf,yang2024swinjscc}.
Semantic and task-oriented communication further reduces transmission overhead by focusing on information relevant to downstream tasks rather than faithful image reconstruction~\cite{zheng2024semantic,Gündüz2022BeyondTB,wang2025role}.
More recently, token-based approaches have enabled finer-grained communication control by selectively transmitting visual tokens or adapting their representations~\cite{rao2021dynamicvit,bolya2023tome,qiao2025token,devoto2026adaptive,erak2026adaptive}.
These approaches demonstrate that reducing task-irrelevant information can substantially improve communication efficiency.

However, reducing transmitted semantic information may compromise downstream inference reliability.
Although token selection and representation compression reduce communication overhead, aggressive information reduction may discard visual content essential for accurate task inference.
Moreover, LEO downlink conditions vary with satellite motion, propagation, and fading~\cite{kodheli2021satellite,khawaja2025channel}, making the amount of information required for reliable inference dependent on channel conditions.
Existing communication approaches primarily optimize reconstruction quality or aggregate task--communication trade-offs, without directly controlling the reliability of reported inference outputs.
Although conformal risk control (CRC) and related calibration methods provide approaches for prediction-level reliability assessment
~\cite{angelopoulos2023conformal, angelopoulos2022conformalrisk,cohen2024cvcrc},
they are generally considered separately from adaptive semantic transmission.

Consequently, existing approaches lack an integrated mechanism to minimize semantic transmission overhead while controlling the error rate of accepted inference outputs.
This motivates reliability-constrained semantic communication for LEO satellite--ground collaborative inference.

To address this challenge, we propose \textbf{SatToken}, a task-oriented semantic token communication framework for LEO satellite--ground collaborative inference. SatToken adapts transmitted visual information based on both downstream task requirements and
receiver-side reliability assessment. SatToken establishes a task-conditioned priority among visual tokens and jointly controls the number of selected tokens and the number of channel symbols used to encode each token, enabling fine-grained adjustment of communication cost. Unlike transmission strategies driven solely by channel conditions or intermediate representation quality, SatToken incorporates the reliability of the final task output into subsequent configuration decisions. When a candidate output is rejected, receiver feedback guides the refinement of token selection and
representation ratios, allowing additional task-relevant information to be transmitted under the available communication budget.

We evaluate SatToken on two remote-sensing tasks, AID scene classification and RSVQA-LR visual question answering, under simulated LEO channel conditions. Experimental results demonstrate that SatToken
substantially reduces communication overhead while maintaining accepted-output risk below the prescribed target on both datasets.

Our main contributions are summarized as follows:
\begin{enumerate}

\item We formulate reliability-constrained semantic
token communication for LEO satellite--ground
collaborative inference, aiming to minimize the
cumulative number of transmitted complex symbols
while controlling accepted-output risk.

\item We develop SatToken, which combines
task-conditioned token prioritization with joint
$\alpha$--$r$ adaptation to reduce communication
overhead. A receiver-side CRC-inspired acceptance
mechanism guides feedback-based configuration
refinement according to downstream inference
outcomes.

\item We evaluate SatToken on AID and RSVQA-LR
across 11 SNR conditions. Compared with Adaptive
Token + CRC, SatToken reduces cumulative transmission
by $80.1\%$ and $78.5\%$, respectively, while
achieving accepted-output risks of $9.74\%$ and
$9.66\%$, both below the prescribed target of
$\beta=0.1$. Additional experiments examine
end-to-end efficiency, output availability,
channel robustness, and cross-query
representation reuse.

\end{enumerate}

\begin{table*}[t]
    \centering
    \caption{Comparison of representative communication approaches and SatToken.}
    \label{tab:related_comparison}
    \renewcommand{\arraystretch}{1.15}
    \setlength{\tabcolsep}{3pt}
    \footnotesize

    \begin{tabular*}{\textwidth}{@{\extracolsep{\fill}}lcccccc@{}}
    \toprule
    \textbf{Approach}
    & \textbf{Token Tx.}
    & \textbf{Joint Adapt.}
    & \textbf{Task-query Rank.}
    & \textbf{Receiver CRC}
    & \textbf{Output Gate}
    & \textbf{Config. Refine} \\
    \midrule

    DeepSpace~\cite{sun2025deepspace}
    & \xmark & \xmark & \xmark & \xmark & \xmark & \xmark \\

    TokenCom~\cite{qiao2025token}
    & \cmark & \xmark & \xmark & \xmark & \xmark & \xmark \\

    Adaptive Semantic Token~\cite{devoto2026adaptive}
    & \cmark & \cmark & \xmark & \xmark & \xmark & \xmark \\

    CRC-based Token Comm.~\cite{wang2026robustifying}
    & \cmark & \xmark & \xmark & \cmark & \xmark & \xmark \\

    \midrule

    \textbf{SatToken}
    & \cmark & \cmark & \cmark & \cmark & \cmark & \cmark \\

    \bottomrule
    \end{tabular*}
\end{table*}

\section{Related Work}
\label{sec:related}

\subsection{Communication-Efficient Semantic and Token Transmission}

Existing studies have explored different approaches to reducing communication overhead, ranging from image-oriented transmission to task-oriented semantic communication.
Conventional methods primarily reduce transmitted image data through compression and reconstruction techniques~\cite{gomez2024tackling}.
For example, DeepSpace~\cite{sun2025deepspace} reduces satellite downlink traffic by transmitting low-resolution images and performing super-resolution reconstruction at the ground station.
Deep joint source--channel coding (DJSCC) further improves transmission efficiency by jointly learning source representations and channel mappings~\cite{bourtsoulatze2019deep,yang2024swinjscc,huang2025d2}.
Although these techniques can substantially reduce communication requirements, image-oriented transmission generally emphasizes reconstruction quality rather than directly minimizing the semantic information required for downstream inference.

Semantic and task-oriented communication shifts the focus from image reconstruction to transmitting information relevant to specific tasks~\cite{Gündüz2022BeyondTB,wang2025role,zheng2024semantic}.
For satellite remote sensing, existing studies have investigated semantic feature extraction, selective information transmission, and channel-adaptive coding to reduce downlink overhead~\cite{bui2024semantic,li2025channel,qiu2026task,tan2025adaptive,zhang2025elastic}.
More recently, token-based communication has enabled finer-grained control over transmitted semantic representations.
Building on token pruning and merging techniques~\cite{rao2021dynamicvit,bolya2023tome,cao2024madtp,bergner2025tokencropr}, TokenCom~\cite{qiao2025token} exploits cross-modal context to improve token communication efficiency.
Adaptive semantic communication methods further adjust transmitted representations according to communication and task requirements.
For example, Devoto et al.~\cite{devoto2026adaptive} jointly adapt the number of transmitted tokens and their embedding dimensions, while Erak et al.~\cite{erak2026adaptive} employ adaptive token merging to reduce communication and computation costs.
These approaches demonstrate the effectiveness of semantic adaptation, but their primary optimization objectives concern communication cost, representation efficiency, and aggregate task performance rather than the error rate among accepted inference outputs.

\subsection{Inference Reliability and Feedback-Guided Communication}

Reliable semantic communication requires not only reducing transmission errors but also assessing whether the received information supports reliable downstream inference.
Although communication-oriented methods often evaluate reconstruction quality or average task accuracy, these metrics do not directly determine whether a particular inference output should be accepted.
Conformal prediction and conformal risk control provide calibration-based approaches for assessing predictive uncertainty and controlling specified risks using held-out data~\cite{angelopoulos2023conformal,angelopoulos2022conformalrisk,cohen2024cvcrc}.
Such methods offer a basis for output-level reliability assessment, but their application to communication systems requires connecting acceptance decisions with transmission control.

Feedback-based communication provides another mechanism for improving reliability under imperfect channel conditions.
DeepJSCC-f~\cite{kurka2020deepjsccf} incorporates receiver feedback into image transmission, while satellite-oriented semantic communication has also explored channel feedback for adaptive transmission~\cite{qiu2026task}.
More recently, Wang et al.~\cite{wang2026robustifying} introduce CRC-based selective retransmission for token communication, using calibrated decisions to assess token recovery and request retransmission when necessary.
However, token-recovery reliability and downstream inference reliability address different objectives: accurately recovering transmitted tokens does not necessarily determine whether the resulting task prediction is correct.
Furthermore, retransmission of unreliable tokens differs from refining the amount of semantic information transmitted according to the reliability of the final task output.

Building on these advances, SatToken integrates task-conditioned token adaptation with downstream inference reliability assessment, using task-output acceptance decisions to guide transmission configuration refinement under the available communication budget. Table~\ref{tab:related_comparison} summarizes the differences between SatToken and representative communication approaches. The comparison reflects the original methods, whereas the adaptive token
baseline in our experiments is augmented with the same CRC and feedback-guided retransmission mechanisms as SatToken.

\section{System Model and Problem Formulation}
\label{sec:system}
\subsection{System Overview}
\begin{figure*}[t]
    \centering
    \includegraphics[width=0.95\textwidth]{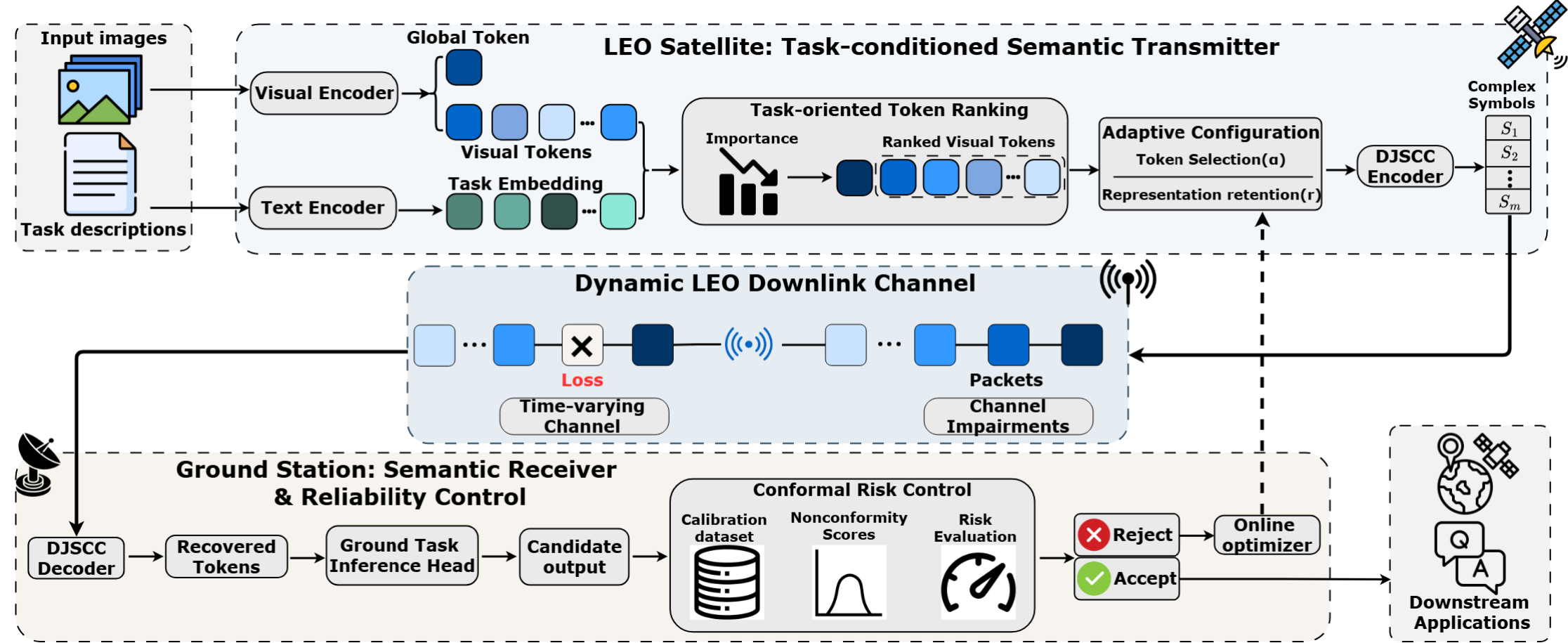}
    \caption{Overall architecture of SatToken. Task-conditioned token ranking and joint adaptation of the token selection ratio $\alpha$ and per-token representation ratio $r$ determine the transmitted semantic
    representation over the dynamic LEO downlink. At the ground station,
    a calibrated acceptance gate evaluates each candidate inference output and triggers feedback-guided refinement upon rejection.}
    \label{fig:system_architecture}
\end{figure*}

SatToken adopts an LEO satellite--ground collaborative inference architecture. The satellite transmits task-relevant semantic representations, while the ground station performs task inference and reliability evaluation. Rejected outputs trigger feedback-guided refinement. The overall architecture is illustrated in
Fig.~\ref{fig:system_architecture}.

We divide each finite LEO contact window into $T$ consecutive time slots, indexed by $\mathcal{T}=\{1,\dots,T\}$. Each slot $t\in\mathcal{T}$ has duration $\Delta_t$,
effective complex-symbol rate $R_t^{\mathrm{ch}}$, and estimated downlink SNR $\widehat{\gamma}_t$. Its available symbol budget is
\begin{equation}
Q_t=\left\lfloor R_t^{\mathrm{ch}}\Delta_t\right\rfloor,
\label{eq:slot_budget}
\end{equation}
where $Q_t$ denotes the maximum number of complex symbols available
in slot $t$. The estimated SNR $\widehat{\gamma}_t$ guides configuration
selection but does not directly determine $Q_t$.

Each slot is assigned one inference task, with all transmission rounds and feedback-guided retransmissions confined to that slot. Since the subsequent analysis focuses on a single time slot, we omit the time-slot index $t$ hereafter for notational simplicity.

\subsection{Task-Oriented Token Selection and Representation Adaptation}
\label{sec:token_selection}

Within the considered slot, the satellite captures an image $x\in\mathbb{R}^{C\times H\times W}$, where $C$, $H$, and $W$ denote its channels, height, and width, respectively, and receives a textual task description $d$. To identify task-relevant visual information for transmission, the description is encoded into a compact task embedding $e=T_\psi(d)\in\mathbb{R}^{d_e}$, where $T_\psi$ is a lightweight text encoder parameterized by $\psi$ and $d_e$ is the embedding dimension. The task embedding is assumed to be available at both the
satellite and the ground station and is therefore excluded from the downlink symbol accounting.

The satellite-side visual encoder maps the input image into a sequence of visual tokens
\begin{equation}
Z=\{z^{\mathrm{g}},z_1,\dots,z_N\},
\label{eq:visual_tokens}
\end{equation}
where $z^{\mathrm{g}}$ is the global token carrying image-level information, $z_i$ is the $i$th non-global visual token, and $N$ is the number of non-global tokens.
Since different visual tokens contribute unequally to the current task, SatToken ranks them according to their relevance to the task description. Specifically, the task embedding $e$ serves as a query to compute an attention-based relevance score:
\begin{equation}
s_i
=
\frac{(W_qe)^\top(W_kz_i)}{\sqrt{d_a}},
\quad i=1,\dots,N,
\label{eq:task_token_score}
\end{equation}
where $W_q$ and $W_k$ are learnable projection matrices and $d_a$ is the attention dimension. Sorting the non-global tokens in descending order of $s_i$ yields the task-conditioned priority permutation $\rho$.

Based on the task-conditioned ranking, SatToken adjusts the number of tokens through a transmission configuration, denoted by $c=(\alpha, r)$. First, the \emph{token selection ratio} $\alpha\in(0,1]$ determines the fraction of non-global visual tokens selected for transmission. Specifically, the top $N_\alpha=\lceil\alpha N\rceil$ tokens are selected according to the priority
permutation $\rho$, together with the global token $z^{\mathrm{g}}$, which is always included.
Second, the \emph{per-token representation ratio} $r\in(0,1]$ determines how many complex symbols encode each selected token. Each selected token is encoded from a $D$-dimensional real-valued feature into $D_r=\lceil rD\rceil$
complex symbols by the DJSCC encoder.

Accordingly, the total number of transmitted complex symbols is
\begin{equation}
U(\alpha,r)
=
(1+N_\alpha)D_r
=
(1+\lceil\alpha N\rceil)\lceil rD\rceil.
\label{eq:symbol_cost}
\end{equation}
The DJSCC encoder maps the selected visual tokens into complex channel symbols. After transmit-power normalization, the resulting symbol sequence is denoted by
$\mathbf{s}^{\mathrm{ch}}\in\mathbb{C}^{U(\alpha,r)}$.

\subsection{Dynamic LEO Downlink Transmission}
\label{sec:downlink}

The complex-symbol sequence $\mathbf{s}^{\mathrm{ch}}$ is transmitted over the LEO downlink. We model the downlink as an equivalent flat block-fading channel that incorporates large-scale propagation loss, log-normal shadowing, and small-scale Rician fading. We assume the channel remains quasi-static within the considered slot, with its characteristics determined by the satellite--ground geometry and propagation conditions~\cite{kodheli2021satellite,khawaja2025channel,choi2024modeling}.

Let $\ell^{\mathrm{sl}}$ denote the satellite--ground slant range. The free-space path loss is given by $L_{\mathrm{fs}}=(4\pi\ell^{\mathrm{sl}}f_c/c_0)^2$,
where $f_c$ is the carrier frequency and $c_0$ is the speed of light.
Additional losses, including atmospheric attenuation, rain attenuation, and pointing loss, are represented by $L_{\mathrm{add}}$. Log-normal shadowing is modeled in the dB domain as $X^{\mathrm{sh}}\sim\mathcal{N}(0,\sigma_{\mathrm{sh}}^2)$, where $\sigma_{\mathrm{sh}}^2$ is the shadowing variance. The corresponding shadowing factor is $L_{\mathrm{sh}}=10^{X^{\mathrm{sh}}/10}$. The resulting large-scale channel power gain is $\zeta=(L_{\mathrm{fs}}L_{\mathrm{add}}L_{\mathrm{sh}})^{-1}$.

Accounting for small-scale Rician fading, the complex channel coefficient is expressed as
\begin{equation}
h =
\sqrt{\zeta}
\left(
\sqrt{\frac{K}{K+1}}e^{j\phi}
+
\sqrt{\frac{1}{K+1}}g
\right),
\label{eq:rician_channel}
\end{equation}
where $K$ is the Rician $K$-factor in linear scale, with $K_{\mathrm{dB}}=10\log_{10}K$, $\phi$ is the line-of-sight phase, and
$g\sim\mathcal{CN}(0,1)$ represents the normalized scattered component.

Accordingly, the received complex symbols at the ground station are given by
\begin{equation}
\mathbf{y} =
\sqrt{P^{\mathrm{tx}}G_{\mathrm{tx}}G_{\mathrm{rx}}}\,
h\mathbf{s}^{\mathrm{ch}}
+\mathbf{n},
\quad
\mathbf{n}\sim
\mathcal{CN}(\mathbf{0},\sigma^2\mathbf{I}),
\label{eq:received_symbols}
\end{equation}
where $P^{\mathrm{tx}}$ is the transmit power, $G_{\mathrm{tx}}$ and $G_{\mathrm{rx}}$ are the transmit and receive antenna gains, respectively, $\sigma^2$ is the noise variance per complex symbol, and $\mathbf{I}$ is the identity matrix of appropriate dimension. 

\subsection{Ground-Side Semantic Recovery and Task Inference}
\label{sec:ground_recovery}

The ground station recovers the selected visual tokens from the received complex-symbol sequence $\mathbf{y}$ using the DJSCC decoder:
\begin{equation}
\widehat{\mathbf{Z}}
=
D_\phi\!\left(\mathbf{y};\alpha,r\right),
\label{eq:ground_decode}
\end{equation}
where $D_\phi$ denotes the DJSCC decoder, and $\widehat{\mathbf{Z}}$ represents the recovered visual tokens.

Without reconstructing the original image, the ground-side task module processes the recovered tokens together with the task embedding $e$ to produce a candidate inference output:
\begin{equation}
\widehat{y}
=
F_g\!\left(\widehat{\mathbf{Z}},e\right),
\label{eq:candidate_output}
\end{equation}
where $F_g$ denotes the ground-side task inference module. The CRC-based acceptance mechanism then evaluates the candidate output before it is reported.

\subsection{Receiver-Side Reliability Calibration and Output Acceptance}
\label{sec:crc}

Given the candidate inference output $\widehat{y}$ from the ground-side task module, SatToken employs a receiver-side acceptance mechanism inspired by conformal risk control (CRC)
~\cite{angelopoulos2022conformalrisk,wang2026robustifying}. The mechanism uses a threshold calibrated on held-out data to assess the reliability of candidate outputs. Let $p_k$ denote the predicted probability of the
$k$th task output. The nonconformity score is defined as $a=1-\max_k\{p_k\}$, where a smaller value indicates higher prediction confidence. For a given threshold $\lambda$, the candidate output is accepted if $a\leq\lambda$.

To determine the acceptance threshold, SatToken performs
offline calibration using a held-out labeled calibration set.
For each calibration sample, the system evaluates candidate
transmission configurations $c=(\alpha,r)$ drawn from a
predefined discrete grid under sampled SNRs and channel
realizations. Each candidate evaluation is associated with
a transmission configuration $c_i$ and an SNR $\gamma_i$,
producing a candidate output $\widehat{y}_i$ and its
nonconformity score $a_i$. The corresponding error indicator
is $\ell_i=\mathbb{I}\{\widehat{y}_i\neq y_i\}$, where $y_i$
is the ground-truth task output. All candidate evaluations
are collected as
\begin{equation}
\mathcal{D}_{\mathrm{cal}}
=
\{(c_i,\gamma_i,a_i,\ell_i)\}_{i=1}^{n_{\mathrm{cal}}},
\label{eq:calibration_data}
\end{equation}
where $n_{\mathrm{cal}}$ denotes the total number of candidate
evaluations. These evaluations are performed separately
rather than as sequential feedback-guided retransmissions.

For a candidate output drawn from the calibration distribution, the accepted-output error risk under threshold $\lambda$ is
\begin{equation}
R_{\mathrm{cand}}(\lambda)
=
\Pr\!\left(
\widehat{y}\neq y\mid a\leq\lambda
\right).
\label{eq:accepted_output_risk}
\end{equation}
Given the prescribed accepted-output risk target $\beta\in(0,1)$, the empirical risk is estimated from the calibration observations as
\begin{equation}
\widehat{R}_{\mathrm{cand}}(\lambda)
=
\frac{
\sum_{i=1}^{n_{\mathrm{cal}}}
\mathbb{I}\{a_i\leq\lambda\}\ell_i
}{
\sum_{i=1}^{n_{\mathrm{cal}}}
\mathbb{I}\{a_i\leq\lambda\}
},
\label{eq:empirical_accepted_risk}
\end{equation}
where only thresholds with at least one accepted calibration observation are considered. The calibrated acceptance threshold is selected as
\begin{equation}
\lambda_\beta
=
\max
\left\{
\lambda\in\Lambda_+:
\widehat{R}_{\mathrm{cand}}(\lambda)\leq\beta
\right\},
\label{eq:crc_threshold}
\end{equation}
where $\Lambda_+$ is the finite set of candidate thresholds with nonzero calibration acceptance, and the maximum is taken over thresholds satisfying the empirical risk target.

The threshold selection in \eqref{eq:crc_threshold} is based on the empirical accepted-output risk of the calibration candidates.
Since the accepted-output risk is not necessarily monotonic with respect to the acceptance threshold, this calibration rule does not directly inherit the finite-sample guarantees of standard CRC. Moreover, the offline calibration evaluates individual candidate transmissions, whereas online inference involves feedback-guided configuration refinement. Therefore, the prescribed target $\beta$ is treated as an empirical reliability objective, and the resulting accepted-output risk
is evaluated on a held-out test set.

The calibrated threshold $\lambda_\beta$ is fixed before online inference. For each candidate output, the ground station computes its nonconformity score $a$ and accepts $\widehat{y}$ if $a\leq\lambda_\beta$. Otherwise, the output is rejected, and the nonconformity gap is computed as
\begin{equation}
\delta=[a-\lambda_\beta]_+,
\label{eq:crc_gap}
\end{equation}
where $[u]_+=\max\{u,0\}$. The gap $\delta$ is fed back to the satellite to guide subsequent transmission configuration refinement.
Since the acceptance threshold is calibrated offline, abrupt changes in channel SNR may affect the accepted-output risk during online inference.
We further evaluate $R_{\rm acc}$ under an unexpected intra-slot SNR drop in Sec.~\ref{subsec:intraslot_robustness}.

\subsection{Search Problem Formulation}
\label{sec:optimization}

We formulate SatToken's online configuration problem as a
multi-round configuration search within a communication slot.
In round $m$, the system selects a transmission configuration
$c_m=(\alpha_m,r_m)$, where $\alpha_m\in(0,1]$ is the token
selection ratio and $r_m\in(0,1]$ is the per-token
representation ratio. For online implementation, the admissible
pairs $(\alpha_m,r_m)$ are drawn from the finite set of supported
configurations $\mathcal{C}_{\mathrm{grid}}\subset(0,1]^2$. 
Each executed round incurs a
complex-symbol cost $U(c_m)$ and produces a candidate inference
output with nonconformity score $a_m$.

Let $\tau$ denote the actual number of transmission
rounds executed before termination, regardless of whether the
final candidate output is accepted. Thus,
$1\leq\tau\leq M_{\max}$. Transmission terminates when a
candidate output satisfies the calibrated acceptance criterion,
the maximum number of rounds is reached, or no budget-feasible
refinement remains.
We define the final output acceptance indicator as
\begin{equation}
A_\tau=\mathbb{I}\!\left\{a_\tau\leq\lambda_\beta\right\},
\label{eq:final_acceptance}
\end{equation}
where $A_\tau=\mathbf1$ indicates that the final candidate output is
accepted and reported, whereas $A_\tau=\mathbf0$ indicates that the task
terminates without an accepted output. 
The threshold
$\lambda_\beta$ implements the empirically calibrated
acceptance rule; the accepted-output risk of the complete
adaptive policy is evaluated empirically on held-out test data.

Let $b_m$ denote the remaining symbol budget before round
$m$. It is initialized as $b_1=Q$ and updated after each
executed round. We assume that
$Q\geq U(\alpha_{\min},r_{\min})$,
ensuring at least one feasible transmission configuration
for each task, where $\alpha_{\min}$ and $r_{\min}$
denote the minimum supported ratios.
The per-task configuration search is formulated as
\begin{equation}
\begin{aligned}
\min_{\tau,\{c_m\}_{m=1}^{\tau}}
\quad
& \sum_{m=1}^{\tau}U(c_m)\\
\mathrm{s.t.}\quad
& b_1=Q,\\
& U(c_m)\leq b_m,
\quad m=1,\ldots,\tau,\\
& b_{m+1}=b_m-U(c_m),
\quad m=1,\ldots,\tau,\\
& c_m\in\mathcal{C}_{\mathrm{grid}},
\quad m=1,\ldots,\tau,\\
& 
A_\tau = 1,
\\
& 1\leq\tau\leq M_{\max}.
\end{aligned}
\label{eq:online_problem}
\end{equation}
The formulation characterizes the minimum-cost
transmission sequence that yields an accepted output
under the available symbol budget.
The remaining-budget update ensures that each selected
configuration fits within the remaining symbol budget.
If no accepted output can be obtained within the
available budget and maximum number of rounds,
the task terminates without an accepted output.

To progressively increase the amount of transmitted semantic information after rejection, the configuration sequence follows the monotone refinement constraints
\begin{equation}
\alpha_{m+1}\geq\alpha_m,\qquad
r_{m+1}\geq r_m,
\label{eq:monotone_refinement}
\end{equation}
with at least one strict inequality for each refinement. The feedback gap $\delta_m$ guides the selection of the subsequent configuration within the remaining symbol budget.

The cumulative communication cost is
\begin{equation}
U^{\mathrm{tx}}=\sum_{m=1}^{\tau}U(c_m) \leq Q.
\label{eq:cumulative_transmission}
\end{equation}
This cost includes all executed rounds, including trajectories
that terminate without an accepted output. The resulting online
search procedure is presented in Sec.~\ref{sec:algorithm}.

\section{Empirical-Risk-Guided Online Configuration Search}
\label{sec:algorithm}

\begin{algorithm}[t]
\caption{Online Configuration Search}
\label{alg:sattoken_online}
\begin{algorithmic}[1]

\Require $x,d,\widehat{\gamma},\beta,\lambda_\beta,
\mathcal{R}_{\mathrm{cal}},\mathcal{C}_{\mathrm{grid}},
Q,M_{\max}$
\Ensure Accepted output $\widehat{y}$ or no accepted output

\State Compute $e$, $Z$, and task-conditioned priority $\rho$
\State Obtain task preferences
$(\alpha_{\mathrm{pref}},r_{\mathrm{pref}})$ from $e$
\State $U_{\mathrm{used}}\gets 0$
\State $\mathcal{F}\gets
\{c\in\mathcal{C}_{\mathrm{grid}}:U(c)\leq Q\}$
\State Compute initial search bounds
$\underline{\alpha}_1$ and $\underline{r}_1$
\State Filter $\mathcal{F}$ using the initial bounds
with fallback
\State $c_1\gets
\textsc{SelectCandidate}(\mathcal{F})$

\For{$m=1$ to $M_{\max}$}

    \State Encode and transmit selected tokens under $c_m$
    \State Decode and infer to obtain $\widehat{y}_m$ and $a_m$
    \State $U_{\mathrm{used}}\gets
    U_{\mathrm{used}}+U(c_m)$

    \If{$a_m\leq\lambda_\beta$}
        \State \Return $\widehat{y}_m$
    \EndIf

    \If{$m=M_{\max}$}
        \State \textbf{break}
    \EndIf

    \State Compute $\delta_m=[a_m-\lambda_\beta]_+$
    \State Update $\widehat{\gamma}$ if available

    \State Construct $\mathcal{F}_{m+1}$
    using \eqref{eq:feasible_candidates}

    \If{$\mathcal{F}_{m+1}=\emptyset$}
        \State \textbf{break}
    \EndIf

    \State Compute search bounds using
    \eqref{eq:feedback_bounds}

    \State Filter $\mathcal{F}_{m+1}$ using the search
    bounds with fallback to obtain $\mathcal{F}$

    \State $c_{m+1}\gets
    \textsc{SelectCandidate}(\mathcal{F})$

\EndFor

\State \Return no accepted output

\end{algorithmic}
\end{algorithm}

It is challenging to solve \eqref{eq:online_problem} because output acceptance can only be determined after transmission and ground-side inference. Exhaustively testing candidate configurations
online would incur substantial communication overhead. SatToken therefore combines offline risk estimation with online configuration selection and feedback-guided refinement, as summarized in
Algorithm~\ref{alg:sattoken_online}.

\subsection{Offline configuration-risk estimation.}
Let $\mathcal{A}_{\mathrm{grid}}$ and
$\mathcal{R}_{\mathrm{grid}}$ denote the supported
values of $\alpha$ and $r$, respectively, and define
$\mathcal{C}_{\mathrm{grid}}
=\mathcal{A}_{\mathrm{grid}}
\times\mathcal{R}_{\mathrm{grid}}$.
Using the calibrated threshold $\lambda_\beta$,
SatToken constructs an SNR-conditioned
configuration-risk table $\mathcal{R}_{\mathrm{cal}}$
from the offline calibration data.
Let $\mathcal{B}_b$ denote the SNR interval
corresponding to bin $b$. Based on
$\mathcal{D}_{\mathrm{cal}}$ in
\eqref{eq:calibration_data}, we define
$\mathcal{I}_{b,c}=
\{i:c_i=c,\ \gamma_i\in\mathcal{B}_b\}$
as the index set of calibration observations
associated with configuration $c$ and SNR bin $b$.
The empirical accepted-output risk is estimated as
\begin{equation}
\widehat{R}_b^{\mathrm{raw}}(c)
=
\frac{
\sum_{i\in\mathcal{I}_{b,c}}
\mathbb{I}\{a_i\leq\lambda_\beta\}\ell_i
}{
\sum_{i\in\mathcal{I}_{b,c}}
\mathbb{I}\{a_i\leq\lambda_\beta\}
},
\label{eq:raw_config_risk}
\end{equation}
provided that at least one calibration output
is accepted. To obtain a non-increasing risk
estimate across ascending SNR bins, we apply
cumulative-minimum smoothing
$\widehat{R}_b(c)=\min_{1\leq j\leq b}
\widehat{R}_j^{\mathrm{raw}}(c)$
over available risk estimates.

The resulting risk estimates guide online
configuration selection rather than provide
statistical risk guarantees for multi-round
adaptive inference.

\subsection{Risk-guided configuration selection.}

Given the estimated SNR $\widehat{\gamma}$,
SatToken identifies the corresponding SNR bin
$b$ and retrieves the risk estimates
$\widehat{R}_b(c)$. If no SNR bin matches the
estimated SNR, the risk estimates aggregated
across channel conditions are used instead.

A lightweight demand estimator maps the task
embedding $e$ to two preferred ratios,
$(\alpha_{\mathrm{pref}},r_{\mathrm{pref}})$.
Let $\alpha_{\min}$ and $r_{\min}$ denote the
minimum supported ratios in the configuration
grid. The preferred ratios are bounded below
by these minimum values, which are also used
when task-demand information is unavailable.

To incorporate task preferences into candidate
ranking, we define the adjusted communication
cost as
\begin{equation}
\widetilde{U}(c)
=
U(c)\left[
1+\eta\left(
|\alpha-\alpha_{\mathrm{pref}}|
+|r-r_{\mathrm{pref}}|
\right)
\right],
\label{eq:adjusted_cost}
\end{equation}
where $\eta$ controls the influence of task
preferences on candidate ranking.
The actual communication cost remains $U(c)$.

Given a feasible candidate set $\mathcal{F}$,
let $\mathcal{F}_{\mathrm{s}}\subseteq\mathcal{F}$
contain candidates with available risk estimates.
For nonempty $\mathcal{F}_{\mathrm{s}}$,
the configuration selection rule is
\begin{equation}
c^\star=
\underset{c\in\mathcal{F}_{\mathrm{s}}}
{\operatorname{lexargmin}}
\left(
[\widehat{R}_b(c)-\beta]_+,
\widetilde{U}(c)
\right).
\label{eq:candidate_selection}
\end{equation}
The lexicographic minimization prioritizes
configurations satisfying the estimated risk
target and then minimizes the adjusted cost.
If no configuration meets the target, it
prioritizes the smallest risk violation.
Ties are resolved by comparing $U(c)$,
$\alpha$, and $r$, in that order.
If no candidate has an available risk estimate,
selection falls back to the adjusted cost.
Without a calibrated risk table or threshold,
selection is based on the actual communication cost.

To account for channel conditions, we define
the channel pressure as
$p(\widehat{\gamma})=\operatorname{clip}
((\gamma_{\max}-\widehat{\gamma})/
(\gamma_{\max}-\gamma_{\min}),0,1)$,
where $\gamma_{\min}$ and $\gamma_{\max}$
are the SNR bounds used for normalization.
For the initial transmission, the search bounds
are set to $\underline{\alpha}_1=\alpha_{\min}$
and $\underline{r}_1=r_{\min}
+\kappa_\gamma p(\widehat{\gamma})$,
where $\kappa_\gamma$ controls the influence
of channel conditions.
The initial candidate set is filtered using
these bounds. If the resulting set is empty,
the original budget-feasible candidate set
is used instead.

The \textsc{SelectCandidate} function in
Algorithm~\ref{alg:sattoken_online} implements
the configuration selection rule using the current
SNR estimate, risk table, risk target, and
task preferences.
Final output acceptance is determined by
the calibrated threshold $\lambda_\beta$.

\subsection{Feedback-guided refinement.}
When a candidate output is rejected, the ground
station feeds back the nonconformity gap $\delta_m$
to guide configuration refinement. Given the
current configuration $c_m$ and remaining symbol
budget, the feasible candidate set is
\begin{equation}
\begin{aligned}
\mathcal{F}_{m+1}
=\big\{c=(\alpha,r)\in\mathcal{C}_{\mathrm{grid}}:\,
&\alpha\geq\alpha_m,\ r\geq r_m,\\
&c\neq c_m,\\
&U(c)\leq Q-U_{\mathrm{used}}
\big\}.
\end{aligned}
\label{eq:feasible_candidates}
\end{equation}
Here, $U_{\mathrm{used}}$ denotes the cumulative number of complex symbols transmitted up to the current round.

To incorporate receiver feedback and channel
conditions, the search lower bounds are adjusted as
\begin{equation}
\begin{aligned}
\underline{\alpha}_{m+1}
&=\max\left\{
\alpha_m,\alpha_{\min}
+\kappa_\delta\delta_m
\right\},\\
\underline{r}_{m+1}
&=\max\left\{
r_m,r_{\min}
+\kappa_\delta\delta_m
+\kappa_\gamma p(\widehat{\gamma})
\right\},
\end{aligned}
\label{eq:feedback_bounds}
\end{equation}
where $\kappa_\delta$ and $\kappa_\gamma$
are heuristic coefficients controlling the
influence of receiver feedback and channel
conditions, respectively.

SatToken constructs $\mathcal{F}_{m+1}^{\mathrm{fb}}$
by retaining candidates in $\mathcal{F}_{m+1}$
that satisfy both search lower bounds.
If the restricted set is empty, the search
falls back to $\mathcal{F}_{m+1}$.
The next configuration is selected using
\eqref{eq:candidate_selection}.
Each refinement independently encodes and transmits
the selected token representations without reusing
symbols from previous rounds.

\subsection{Complexity Analysis}

Let $N$ denote the number of non-global visual tokens and
$L=|\mathcal{C}_{\mathrm{grid}}|$ the number of supported
transmission configurations. We analyze the online ranking and
configuration-control overhead. The configuration-risk table is
constructed offline; its online lookups are included in the
configuration-search cost.

For fixed projection dimensions, computing the task-conditioned
relevance score for each visual token requires $O(N)$ operations.
Sorting the tokens by their relevance scores requires
$O(N\log N)$ operations. The task-preference estimator has fixed
input and output dimensions, so its cost does not grow with $N$
or $L$.

At initialization, filtering the configuration grid by the symbol
budget and initial search bounds, followed by selecting the
initial configuration, requires $O(L)$ operations. After each
rejected output, constructing and filtering the feasible
refinement set, looking up configuration-risk estimates, and
selecting the next configuration each require a linear scan of
the grid. Since the number of such scans per round is bounded by
a constant, the configuration-control overhead is $O(L)$ per
executed transmission round.

Therefore, for a task with $\tau$ executed transmission rounds,
the online ranking and control complexity is
\begin{equation}
O\left(N\log N+L(\tau+1)\right),
\qquad 1\leq\tau\leq M_{\max}.
\label{eq:online_complexity}
\end{equation}
This bound covers task-conditioned token ranking and online
configuration control. It excludes visual and text feature
extraction, DJSCC encoding and decoding, and downstream task
inference, whose computational costs depend on the corresponding
neural-network modules and are incurred for the executed
transmission rounds.



\begin{table}[t]
\centering
\caption{Training settings.}
\label{tab:training_settings}
\renewcommand{\arraystretch}{1.12}
\setlength{\tabcolsep}{4pt}
\begin{tabularx}{\columnwidth}{
@{}
>{\raggedright\arraybackslash}p{0.46\columnwidth}
>{\raggedright\arraybackslash}X
@{}
}
\toprule
\textbf{Parameter} & \textbf{Setting} \\
\midrule
Optimizer / scheduler & AdamW / cosine annealing \\
Learning rates (S1/S2) & $10^{-4}$ / $5\times10^{-6}$ \\
Batch size & $2$ \\
Loss weights & $1.0/0.1/0.1$ \\
Training SNR range & $[-7.5,20]$ dB \\
\bottomrule
\end{tabularx}
\end{table}

\section{Experiments}
\label{sec:experiments}

\subsection{Experimental Setup}
\label{subsec:experimental_setup}

\textbf{Datasets and tasks.}
We evaluate SatToken on two remote-sensing datasets, AID~\cite{xia2017aid} and RSVQA-LR~\cite{lobry2020rsvqa} for scene classification and visual question answering, respectively, under a simulated dynamic LEO downlink.
AID contains 10,000 remote-sensing images from 30 scene
categories. We use class-stratified training, validation, calibration, and test splits of 60\%, 10\%, 10\%, and 20\%, respectively.

We further evaluate SatToken on the low-resolution split of
RSVQA-LR, which contains 772 Sentinel-2 images and 77,232 visual question--answer instances across comparison, counting, object-presence, and rural/urban questions.
The data are split at the image level into training (49,018), validation (10,005), calibration (8,205), and test (10,004) instances. Each image--question pair is treated as one inference task with one of nine answer classes.

\textbf{VLM and training.}
SatToken is built on TinyRS-R1~\cite{koksal2025tinyrs}, a vision-language model for remote sensing based on Qwen2-VL~\cite{wang2024qwen2vl}. The training settings are detailed in Table
\ref{tab:training_settings}.

We split the visual backbone after the eighth block: token ranking,
selection, and DJSCC encoding are executed on the satellite, while DJSCC decoding and task inference are executed at the ground station. Training proceeds in two stages.
We first train the task-conditioning, token-ranking, DJSCC, and
task-prediction modules with the pretrained backbone frozen.
We then fine-tune the last two satellite-side visual blocks together with the ground-side visual blocks.
For RSVQA-LR, each question serves as task context for a nine-class answer head.

During training, the token selection ratio is sampled as
$\alpha\sim\mathcal{U}(0.1,1.0)$, while the channel SNR is sampled
uniformly from the continuous range $[-7.5,20]$ dB.
One value of $\alpha$ and one SNR realization are sampled per mini-batch and shared by all samples in that batch.
The representation ratio $r$ is sampled uniformly from the
supported discrete values. The training objective combines task-prediction, selected-token reconstruction, and selection-budget losses.

\begin{table}[t]
\centering
\caption{Channel and online evaluation settings.}
\label{tab:channel_settings}
\renewcommand{\arraystretch}{1.12}
\setlength{\tabcolsep}{4pt}
\begin{tabularx}{\columnwidth}{
@{}
>{\raggedright\arraybackslash}p{0.46\columnwidth}
>{\raggedright\arraybackslash}X
@{}
}
\toprule
\textbf{Parameter} & \textbf{Setting} \\
\midrule
Rician $K$ / shadowing std. & $5$ dB / $2$ dB \\
Evaluation SNRs & $-6.25$--$18.75$ dB (step $2.5$) \\
Online $\alpha$ grid & $0.10$--$1.00$ (step $0.05$) \\
Online $r$ grid & $0.125$--$0.500$ (step $0.0625$);
$0.625$--$1.000$ (step $0.125$) \\
Risk target $\beta$ & $0.1$ \\
Maximum rounds $M_{\max}$ & $4$ \\
Task preference weight $\eta$ & $0.02$ \\
Refinement weights $(\kappa_\delta,\kappa_\gamma)$
& $(0.35,0.20)$ \\
\bottomrule
\end{tabularx}
\end{table}

\textbf{Channel and online evaluation.}
We evaluate all methods under the block-fading LEO channel described in Sec.~\ref{sec:downlink} at 11 discrete SNR values from $-6.25$ to $18.75$ dB with a $2.5$-dB interval. 

The settings are summarized in Table 
\ref{tab:channel_settings}.
For each sample--SNR pair, we use three independent channel realizations. The channel pressure is normalized using the training SNR range of $[-7.5,20]$ dB.
Each inference task occupies one communication slot, with the SNR held fixed within the slot. Unless otherwise specified, no additional cumulative symbol budget is imposed in the main experiments,
and the transmission process is limited to $M_{\max}=4$ rounds.
The impact of finite symbol budgets and intra-slot SNR mismatch is examined separately in Sec.~\ref{subsec:symbol_budget} and
Sec.~\ref{subsec:intraslot_robustness}, respectively.

\textbf{CRC calibration and online configuration.}
Using the reserved calibration set, we calibrate $\lambda_\beta$ and
construct the SNR-conditioned configuration-risk table
$\mathcal R_{\rm cal}$ with $\beta=0.1$ following the procedure in
Sec.~\ref{sec:algorithm}. During online evaluation, $\mathcal R_{\rm cal}$ guides configuration preselection, while final output acceptance is determined by the calibrated threshold $\lambda_\beta$.

\textbf{End-to-end latency and reliable throughput.}
We evaluate end-to-end latency using measured processing time and a
representative Landsat-8 link.
The X-band downlink uses a $384$-Mbit/s information rate, rate-$7/8$ LDPC coding, and OQPSK~\cite{mah2012landsat}, corresponding to $219.4$ Msymbol/s ($220$ Msymbol/s in our evaluation). Considering the Landsat-8 orbital altitude of $705$ km~\cite{nasa2026landsat8} and an elevation
angle of $30^\circ$, the calculated one-way propagation delay is approximately $4.15$ ms. Feedback uses the Landsat-8 S-band rate $R_{\mathrm{fb}}^{\mathrm{bit}}=32$ kbit/s~\cite{mah2014landsat8test}
with $B_{\mathrm{fb}}=16$ bits per message.

We measure processing latency with batch size one on a single NVIDIA RTX 4090 for each executed inference trajectory.
Image preprocessing, visual/text encoding, token ranking, and the initial configuration search are executed once.
Each transmission round accumulates token selection, DJSCC encoding/decoding, ground-side inference, nonconformity scoring, and CRC evaluation; a controller update is added only after rejection. Channel-simulation GPU time is excluded.
The separately reported online control overhead, which
is included in $T_{\mathrm{proc}}^{(\tau)}$, comprises the
initial configuration search, CRC decisions, and
feedback-triggered configuration updates.

For a task executing $\tau\geq 1$ transmission attempts,
let $U_m=U(c_m)$ denote the complex-symbol requirement
of round $m$, and let $U^{\mathrm{tx}}=\sum_{m=1}^{\tau}U_m$
denote the cumulative number of transmitted complex
symbols. The end-to-end latency is
\begin{equation}
T_{\mathrm{total}}
=
T_{\mathrm{proc}}^{(\tau)}
+
\frac{U^{\mathrm{tx}}}{R^{\mathrm{ch}}}
+
\tau T_{\mathrm{prop}}^{\mathrm{dl}}
+
(\tau-1)
\left(
T_{\mathrm{prop}}^{\mathrm{ul}}
+
\frac{B_{\mathrm{fb}}}{R_{\mathrm{fb}}^{\mathrm{bit}}}
\right).
\end{equation}
Here, $T_{\mathrm{proc}}^{(\tau)}$ denotes the cumulative
processing latency over all executed transmission attempts,
regardless of whether the final output is accepted.
Reliable throughput is defined as
$\Theta_{\mathrm{rel}}=P_{\mathrm{ac}}/T_{\mathrm{total}}$,
where $P_{\mathrm{ac}}$ is the proportion of accepted
and correct task outputs, and $T_{\mathrm{total}}$
is the mean end-to-end latency in seconds.

\textbf{Baselines and evaluation metrics.}
The full-token and fixed-configuration DJSCC baselines use the same inference backbone, DJSCC modules, channel model, and evaluation
channel realizations as SatToken. \emph{Full-token DJSCC with CRC} and \emph{fixed-configuration DJSCC with CRC} use
$(\alpha,r)=(1,1)$ and $(0.25,0.50)$, respectively.
Both perform one-shot transmission, and their CRC thresholds are calibrated independently on the same calibration split.
Their counterparts without CRC use the same configurations and report every inference output.

We also include uncompressed RGB and JPEG (quality factor 50) as conventional communication references.
Both use OQPSK with rate-$7/8$ LDPC coding; a payload of $b$ bytes therefore requires $\lceil32b/7\rceil$ complex symbols.

We adopt Adaptive Semantic Token Communication proposed by Devoto et al.~\cite{devoto2026adaptive} as an external adaptive semantic communication baseline. To ensure a fair comparison, we augment
this method with the same receiver-side CRC and feedback-guided retransmission mechanisms as SatToken. The resulting baseline is referred to as \emph{Adaptive Token + CRC}. Both methods are evaluated on AID and RSVQA-LR under consistent dataset splits, SNR conditions, channel realizations, risk targets, and symbol-accounting rules.

We report task accuracy over all channel trials, regardless of whether the candidate output is ultimately accepted by the CRC gate, together with accepted-output risk, acceptance rate, accepted-and-correct rate, and cumulative transmitted complex symbols.
With $A_i\in\{0,1\}$ indicating whether trial $i$ is accepted, the empirical accepted-output risk is
\begin{equation}
R_{\mathrm{acc}}
=
\frac{
\sum_{i=1}^{N_{\mathrm{trial}}}
A_i\,\mathbb{I}\{\widehat y_i\neq y_i\}
}{
\sum_{i=1}^{N_{\mathrm{trial}}}A_i
}.
\label{eq:experimental_accepted_risk}
\end{equation}
For methods without an acceptance mechanism, $A_i=1$ for every trial, so $R_{\mathrm{acc}}$ reduces to the overall task error rate.
For RSVQA-LR, task accuracy is computed over all question--answer pairs. Unless otherwise stated, \emph{Symbols} denotes the cumulative number of complex symbols transmitted across all executed attempts for one inference task, averaged over the reported trials. Unless otherwise specified, all aggregate metrics are computed over the evaluation trials pooled across the 11 SNR conditions.

\subsection{Overall Performance Comparison}
\label{subsec:baseline_results}

\begin{table*}[t]
\centering
\caption{Communication and reliability performance on AID and RSVQA-LR.}
\label{tab:baseline_results}
\setlength{\tabcolsep}{3.5pt}
\renewcommand{\arraystretch}{1.12}

\begin{tabular*}{\textwidth}{@{\extracolsep{\fill}}c|lccccc@{}}
\hline
\textbf{Dataset}
& \textbf{Method}
& \textbf{Accuracy (\%)}
& \textbf{$R_{\rm acc}$ (\%)}
& \textbf{Acceptance (\%)}
& \textbf{Accepted \& correct (\%)}
& \textbf{Symbols ($\times 10^3$)} \\
\hline
\multirow{8}{*}{AID}
& Full-token DJSCC + CRC
& 88.47 & 8.86 & 94.60 & 86.21 & 2259.20 \\
& Fixed-config. DJSCC + CRC
& 88.44 & 8.51 & 93.57 & 85.61 & 282.88 \\
\cline{2-7}
& Uncompressed RGB
& 88.65 & 11.35 & 100.00 & 88.65 & 4937.14 \\
& JPEG ($\mathrm{QF}=50$)
& 79.52 & 20.48 & 100.00 & 79.52 & 189.26 \\
& Full-token DJSCC
& 88.47 & 11.53 & 100.00 & 88.47 & 2259.20 \\
& Fixed-config. DJSCC
& 88.44 & 11.56 & 100.00 & 88.44 & 282.88 \\
\cline{2-7}
& Adaptive Token + CRC
& 88.03 & 10.99 & 96.68 & 86.05 & 475.20 \\
\cline{2-7}
& \textbf{SatToken(Ours)}
& 88.48 & 9.74 & 96.43 & 87.03 & 94.53 \\
\hline
\multirow{4}{*}{RSVQA-LR}
& Full-token DJSCC + CRC
& 82.94 & 9.27 & 75.85 & 68.82 & 416.00 \\
& Fixed-config. DJSCC + CRC
& 82.85 & 9.34 & 75.71 & 68.64 & 52.48 \\
& Adaptive Token + CRC
& 80.75 & 12.19 & 77.83 & 68.34 & 83.57 \\
\cline{2-7}
& \textbf{SatToken(Ours)}
& 84.21 & 9.66 & 82.45 & 74.49 & 17.97 \\
\hline
\end{tabular*}
\end{table*}

\begin{table*}[t]
\centering
\caption{Ablation study of SatToken on AID and RSVQA-LR.}
\label{tab:ablation_system}
\setlength{\tabcolsep}{3.5pt}
\renewcommand{\arraystretch}{1.12}

\begin{tabular*}{\textwidth}{@{\extracolsep{\fill}}c|lccccc@{}}
\hline
\textbf{Dataset}
& \textbf{Method}
& \textbf{Accuracy (\%)}
& \textbf{$R_{\rm acc}$ (\%)}
& \textbf{Acceptance (\%)}
& \textbf{Accepted \& correct (\%)}
& \textbf{Symbols ($\times 10^3$)} \\
\hline
\multirow{5}{*}{AID}
& \textbf{SatToken(Ours)}
& 88.48 & 9.74 & 96.43 & 87.03 & 94.53 \\
\cline{2-7}
& w/o CRC
& 88.24 & 11.76 & 100.00 & 88.24 & 64.68 \\
& w/o refinement
& 88.24 & 8.69 & 93.69 & 85.55 & 64.68 \\
& $\alpha$-only ($r=0.50$)
& 88.46 & 9.65 & 96.29 & 87.00 & 181.63 \\
& $r$-only ($\alpha=0.25$)
& 88.59 & 9.97 & 96.96 & 87.29 & 214.92 \\
\hline
\multirow{4}{*}{RSVQA-LR}
& \textbf{SatToken(Ours)}
& 84.21 & 9.66 & 82.45 & 74.49 & 17.97 \\
\cline{2-7}
& w/o CRC
& 84.18 & 15.82 & 100.00 & 84.18 & 11.37 \\
& w/o refinement
& 84.18 & 9.47 & 81.84 & 74.09 & 11.37 \\
& Visual-only
& 83.98 & 8.10 & 75.51 & 69.40 & 20.29 \\
\hline
\end{tabular*}
\end{table*}

We evaluate SatToken on AID and RSVQA-LR to assess
its communication efficiency and downstream inference
reliability across scene classification and
question-conditioned inference tasks.
The AID evaluation includes both conventional
communication methods and semantic communication
baselines, while the RSVQA-LR evaluation focuses
on methods employing the same receiver-side
reliability control mechanism.

As reported in Table~\ref{tab:baseline_results},
SatToken achieves the lowest communication overhead
among all evaluated methods on both datasets,
requiring only $94.53$ and $17.97$ thousand complex
symbols per task, respectively.
Meanwhile, it achieves task accuracies of $88.48\%$
and $84.21\%$, with accepted-output risks of $9.74\%$
and $9.66\%$, both below the prescribed risk target
of $\beta=0.1$.

Compared with Adaptive Token Comm. augmented with
the same CRC and feedback-guided retransmission
mechanisms, SatToken reduces cumulative transmission
by $80.1\%$ on AID and $78.5\%$ on RSVQA-LR,
while improving task accuracy from $88.03\%$ to
$88.48\%$ and from $80.75\%$ to $84.21\%$,
respectively.
It also reduces accepted-output risk from $10.99\%$
to $9.74\%$ on AID and from $12.19\%$ to $9.66\%$
on RSVQA-LR.
Although acceptance decreases slightly on AID,
it increases from $77.83\%$ to $82.45\%$ on RSVQA-LR.
Moreover, the accepted-and-correct rate improves
from $86.05\%$ to $87.03\%$ on AID and from
$68.34\%$ to $74.49\%$ on RSVQA-LR.
These results demonstrate the effectiveness of
SatToken's semantic token communication model
in improving communication efficiency and
inference reliability under the same reliability
control mechanisms.

Compared with full-token DJSCC with CRC,
SatToken reduces cumulative transmission by
$95.8\%$ on AID and $95.7\%$ on RSVQA-LR.
The corresponding reductions relative to
fixed-configuration DJSCC with CRC are $66.6\%$
and $65.8\%$, respectively.
Although these baselines achieve lower
accepted-output risks, SatToken empirically meets
the same prescribed risk target while providing
higher output availability and substantially
reducing communication overhead on both datasets.

The importance of receiver-side reliability
control is further reflected in the AID results.
Without CRC, full-token and fixed-configuration
DJSCC report all inference outputs, resulting in
error rates of $11.53\%$ and $11.56\%$, respectively,
both exceeding the prescribed risk target.
Among conventional communication methods,
uncompressed RGB achieves comparable task accuracy
but incurs the highest communication overhead,
whereas JPEG reduces transmission requirements
at the expense of task accuracy, which drops
to $79.52\%$.

\subsection{Ablation Study}
\label{subsec:ablation}
















We conduct ablation studies to investigate the
contributions of the key components of SatToken.
Receiver-side reliability control is evaluated
on both AID and RSVQA-LR, while AID is used to
examine joint configuration adaptation and
RSVQA-LR to assess task-conditioned token ranking.
All experiments use the same 11 SNR conditions
as the main evaluation, with results summarized
in Table~\ref{tab:ablation_system}.

\paragraph{Receiver-side reliability control.}
Removing CRC increases $R_{\rm acc}$ from
$9.74\%$ to $11.76\%$ on AID and from $9.66\%$
to $15.82\%$ on RSVQA-LR, both exceeding the
prescribed risk target of $10\%$.
The \emph{w/o refinement} variant terminates
after the first transmission while retaining
CRC-based acceptance.
Without refinement, acceptance decreases from
$96.43\%$ to $93.69\%$ on AID and from $82.45\%$
to $81.84\%$ on RSVQA-LR, although the
accepted-output risks remain below the target.
These results indicate that receiver-side
acceptance reduces accepted-output risk,
while feedback-guided refinement improves
output availability at the cost of additional
transmissions.

\paragraph{Joint configuration adaptation.}
The $\alpha$-only and $r$-only variants fix
$r=0.50$ and $\alpha=0.25$, respectively,
while retaining CRC-based acceptance and
feedback-guided refinement.
On AID, SatToken reduces the cumulative
symbol requirement by $48.0\%$ and $56.0\%$
compared with the $\alpha$-only and $r$-only
variants, respectively, while maintaining
comparable inference accuracy, acceptance,
and accepted-output risk.
These results demonstrate that jointly adapting
the token selection ratio $\alpha$ and
representation ratio $r$ improves communication
efficiency over adapting either dimension alone.

\paragraph{Task-conditioned token ranking.}
The \emph{Visual-only} variant removes question
context from satellite-side token ranking while
retaining the same ground-side inference task.
On RSVQA-LR, incorporating task context reduces
the symbol requirement by $11.4\%$, increases
acceptance from $75.51\%$ to $82.45\%$, and
improves the accepted-and-correct rate from
$69.40\%$ to $74.49\%$.
Although Visual-only achieves a lower
accepted-output risk, its lower acceptance
rate limits output availability.
These results demonstrate that task-conditioned
token ranking improves communication efficiency
and increases the availability of reliable
inference outputs.

\begin{table*}[t]
\centering
\caption{End-to-end efficiency under the representative
LEO link.}
\label{tab:efficiency_latency}

\setlength{\tabcolsep}{3.5pt}
\renewcommand{\arraystretch}{1.12}

\begin{tabular*}{\textwidth}{
@{\extracolsep{\fill}}
lccccc
@{}
}
\toprule
\textbf{Method}
& \textbf{$R_{\rm acc}$ (\%)}
& \textbf{Symbols ($\times10^3$)}
& \textbf{Comm. (ms)}
& \textbf{E2E (ms)}
& \textbf{Reliable throughput (tasks/s)} \\
\midrule

Uncompressed RGB
& 11.35 & 4937.14 & 26.59 & 77.01 & 11.51 \\

JPEG ($\mathrm{QF}=50$)
& 20.50 & 189.26 & 5.01 & 59.06 & 13.46 \\

Full-token DJSCC
& 11.59 & 2259.20 & 14.42 & 63.91 & 13.83 \\

Fixed-config. DJSCC
& 11.56 & 282.88 & 5.44 & 54.85 & 16.12 \\

\midrule

Adaptive Token + CRC
& 10.99 & 475.20 & 8.04 & 65.36 & 13.17 \\

\midrule

\textbf{SatToken(Ours)}
& 9.93 & 119.06 & 5.95 & 59.31 & 14.72 \\

\bottomrule
\end{tabular*}
\end{table*}

\subsection{End-to-End Efficiency and Reliable Throughput}
\label{subsec:efficiency_latency}

\begin{figure}[t]
    \centering
    \includegraphics[width=\linewidth]{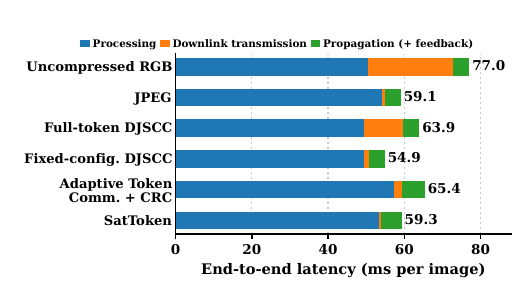}
    \caption{End-to-end latency breakdown under the
    representative LEO link.}
    
    \label{fig:resource_latency_breakdown}
\end{figure}

\begin{figure}[t]
    \centering
    \begin{minipage}[t]{0.50\columnwidth}
        \centering
        \includegraphics[
            width=\linewidth,
            trim=5pt 1.5pt 0.5pt 1.5pt,
            clip
        ]{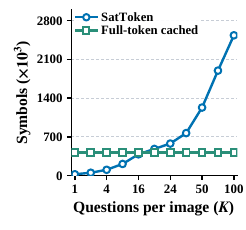}\par
        \vspace{0.3mm}
        \makebox[\linewidth][l]{
            \hspace*{0.26\linewidth}
            \makebox[0.71\linewidth][c]{
                \footnotesize\bfseries (a) Communication cost
            }
        }\par
    \end{minipage}%
    \begin{minipage}[t]{0.50\columnwidth}
        \centering
        \includegraphics[
            width=\linewidth,
            trim=5pt 1.5pt 0.5pt 1.5pt,
            clip
        ]{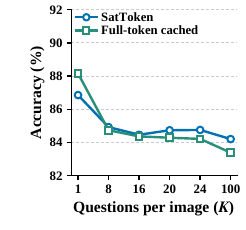}\par
        \vspace{0.3mm}
        \makebox[\linewidth][l]{
            \hspace*{0.26\linewidth}
            \makebox[0.71\linewidth][c]{
                \footnotesize\bfseries (b) Task accuracy
            }
        }\par
    \end{minipage}

    \vspace{1.2mm}

    \begin{minipage}[t]{0.50\columnwidth}
        \centering
        \includegraphics[
            width=\linewidth,
            trim=5pt 1.5pt 0.5pt 1.5pt,
            clip
        ]{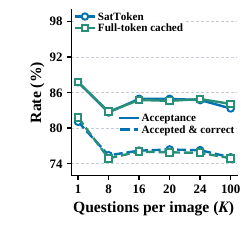}\par
        \vspace{0.3mm}
        \makebox[\linewidth][l]{
            \hspace*{0.26\linewidth}
            \makebox[0.71\linewidth][c]{
                \footnotesize\bfseries (c) Output availability
            }
        }\par
    \end{minipage}%
    \begin{minipage}[t]{0.50\columnwidth}
        \centering
        \includegraphics[
            width=\linewidth,
            trim=5pt 1.5pt 0.5pt 1.5pt,
            clip
        ]{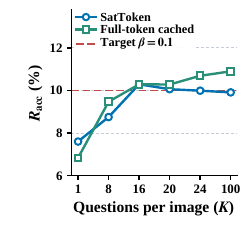}\par
        \vspace{0.3mm}
        \makebox[\linewidth][l]{
            \hspace*{0.26\linewidth}
            \makebox[0.71\linewidth][c]{
                \footnotesize\bfseries (d) Accepted-output risk
            }
        }\par
    \end{minipage}

    \caption{Multi-query reuse analysis on RSVQA-LR.
    Comparison of cumulative transmission cost,
    task accuracy, output availability, and
    accepted-output risk between SatToken and
    full-token caching.}
    
    \label{fig:multi_query_reuse}
\end{figure}

\begin{figure*}[t]
    \centering

    \begin{minipage}[t]{0.32\textwidth}
        \centering
        \includegraphics[width=\linewidth]{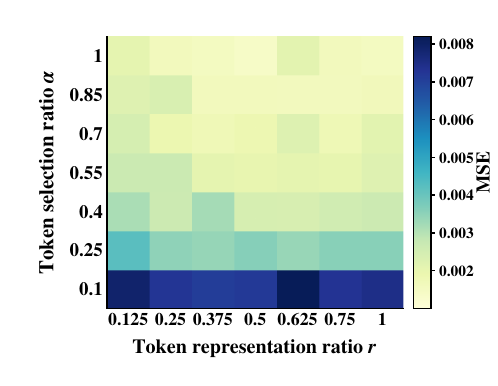}

        \vspace{1mm}
        {\footnotesize\bfseries (a) Token-recovery MSE}
    \end{minipage}
    \hfill
    \begin{minipage}[t]{0.32\textwidth}
        \centering
        \includegraphics[width=\linewidth]{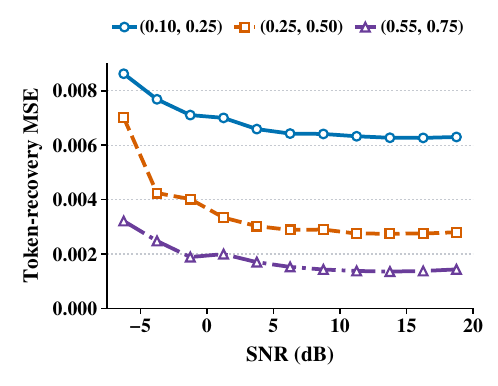}

        \vspace{1mm}
        {\footnotesize\bfseries (b) Token-recovery MSE vs. SNR}
    \end{minipage}
    \hfill
    \begin{minipage}[t]{0.32\textwidth}
        \centering
        \includegraphics[width=\linewidth]{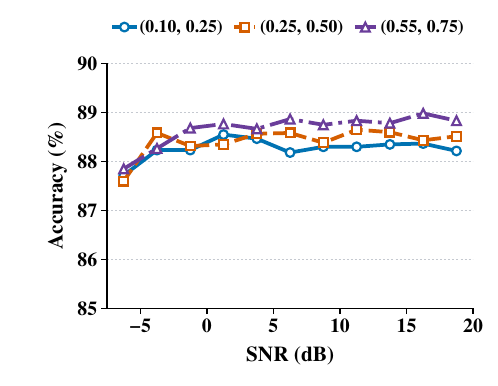}

        \vspace{1mm}
        {\footnotesize\bfseries (c) Accuracy vs. SNR}
    \end{minipage}

    \caption{Controlled configuration analysis of token-recovery
    MSE and inference accuracy across different token selection
    ratios, representation ratios, and SNR conditions.}
    
    \label{fig:controlled_configuration}
\end{figure*}

\begin{figure*}[t]
    \centering

    \begin{minipage}[t]{0.34\textwidth}
        \centering
        \includegraphics[width=\linewidth]{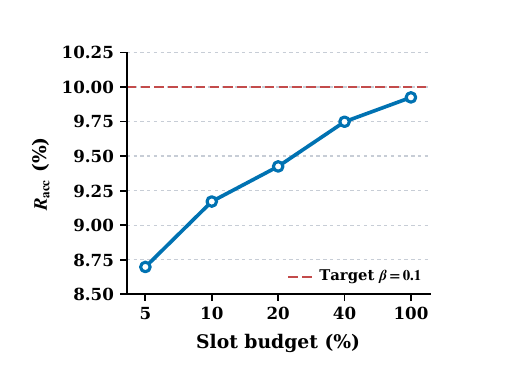}

        \vspace{1mm}
        {\footnotesize\bfseries (a) Accepted-output risk}
    \end{minipage}%
    \hspace{-0.01\textwidth}%
    \begin{minipage}[t]{0.34\textwidth}
        \centering
        \includegraphics[width=\linewidth]{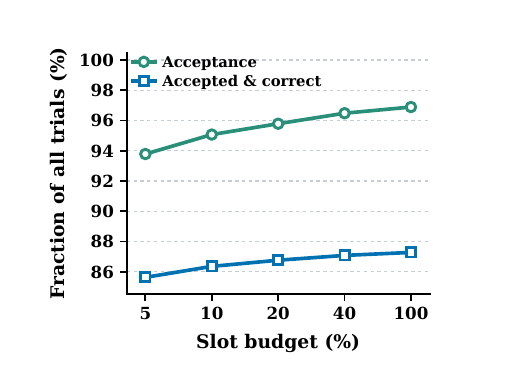}

        \vspace{1mm}
        {\footnotesize\bfseries (b) Output availability}
    \end{minipage}%
    \hspace{-0.01\textwidth}%
    \begin{minipage}[t]{0.34\textwidth}
        \centering
        \includegraphics[width=\linewidth]{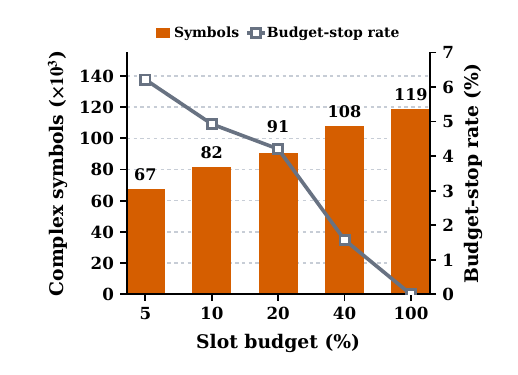}

        \vspace{1mm}
        {\footnotesize\bfseries (c) Cost and budget stops}
    \end{minipage}

    \caption{Impact of the slot symbol budget on output reliability,
    availability, and communication cost.}
    
    \label{fig:symbol_budget}
\end{figure*}

The end-to-end evaluation uses the same 11 nominal SNR
conditions and channel model as Table~\ref{tab:baseline_results},
but with independently sampled channel realizations.
Thus, the specific fading and noise realizations differ
between the two evaluations. Because CRC rejection and
retransmission depend on these realizations, the average
cumulative symbol count of SatToken changes from
$94.53\times10^3$ to $119.06\times10^3$ complex symbols,
while the symbol-accounting rule remains unchanged.
Communication latency includes symbol transmission,
propagation, and feedback when retransmission is triggered.

As shown in Table~\ref{tab:efficiency_latency} and
Fig.~\ref{fig:resource_latency_breakdown},
SatToken achieves $59.31$ ms end-to-end latency and
$14.72$ tasks/s reliable throughput, while maintaining
$R_{\rm acc}=9.93\%$ below the $10\%$ target.
Its online control overhead is only $0.88$ ms per task.

Compared with conventional image transmission,
SatToken reduces the symbol requirement from
$4937.14\times10^3$ for uncompressed RGB to
$119.06\times10^3$, while lowering latency from
$77.01$ to $59.31$ ms.
Although JPEG achieves a similar latency of $59.06$ ms,
its $R_{\rm acc}=20.50\%$ substantially exceeds the
reliability target.
Compared with full-token DJSCC without CRC,
SatToken reduces cumulative symbols by $94.73\%$
and lowers $R_{\rm acc}$ from $11.59\%$ to $9.93\%$.
The fixed-configuration baseline is slightly faster
($54.85$ ms), but its accepted-output risk of
$11.56\%$ exceeds the prescribed risk target.

Compared with Adaptive Token + CRC, SatToken
reduces cumulative transmission by $74.9\%$ and
end-to-end latency from $65.36$ to $59.31$ ms,
corresponding to a $9.3\%$ reduction.
The reported reliable throughput increases from
$13.17$ to $14.72$ tasks/s, while accepted-output risk
decreases from $10.99\%$ to $9.93\%$.
Since both methods employ CRC-based acceptance and
feedback-guided retransmission, this comparison
highlights the communication efficiency of SatToken's
underlying semantic token transmission model.

\subsection{Multi-Query Reuse and Communication Efficiency}
\label{subsec:multi_query_reuse}

In practical remote-sensing applications, the same image
may be used to answer multiple questions. Although
task-conditioned token transmission reduces communication
overhead for individual questions, its cumulative cost
may increase when different questions require separate
transmissions. In contrast, transmitting a complete visual
representation once allows the ground station to reuse
the received information across multiple questions.
This motivates an evaluation of the communication
trade-off between task-conditioned transmission and
cross-query representation reuse.

To investigate this trade-off, we compare SatToken with
a full-token caching baseline. SatToken performs a separate
task-conditioned transmission for each question, whereas
Full-token Cached transmits the complete visual-token
representation once per image and stores the decoded tokens
at the ground station. Subsequent questions are answered
using the cached representation without additional
visual-token transmission. Both strategies employ
receiver-side output acceptance.

We evaluate 100 RSVQA-LR test images over 11 SNR conditions,
with three channel realizations per evaluation point and
random seed 42. All evaluated configurations are executable
under the considered communication budgets.

As shown in Fig.~\ref{fig:multi_query_reuse}(a), SatToken reduces
cumulative transmission by $94.34\%$, $49.57\%$, and $7.65\%$ relative
to full-token caching when each image is queried $K=1$, $8$, and $16$
times, respectively. The advantage diminishes as $K$ increases:
SatToken requires $384.19\times10^3$ symbols per image at $K=16$,
compared with $416.00\times10^3$ for full-token caching, but requires
$481.60\times10^3$ at $K=20$. Thus, the observed communication-cost
crossover lies between these two tested settings. At $K=100$, full-token caching requires only $416.00\times10^3$ symbols, compared with $2535.73\times10^3$ for SatToken, corresponding to an $83.59\%$ reduction relative to SatToken.

Fig.~\ref{fig:multi_query_reuse}(b)--(d) shows that the two methods
achieve comparable task performance at high query counts. At $K=100$,
SatToken attains $84.20\%$ accuracy, a $75.07\%$ accepted-and-correct
rate, and $R_{\rm acc}=9.91\%$, compared with $83.38\%$, $74.92\%$,
and $10.90\%$, respectively, for full-token caching. The observed
risk slightly exceeds the $10\%$ target for some evaluated settings,
including SatToken at $K=16$ and $K=20$; therefore, target satisfaction
is not assumed for every query count. Overall, the results reveal a
trade-off between task-conditioned transmission and cross-query
representation reuse: SatToken is more communication-efficient for
sparse queries, whereas full-token caching becomes more economical
when many questions reuse the same image representation.

\begin{figure*}[t]
    \centering
    \begin{minipage}[t]{0.34\textwidth}
        \centering
        \includegraphics[width=\linewidth]{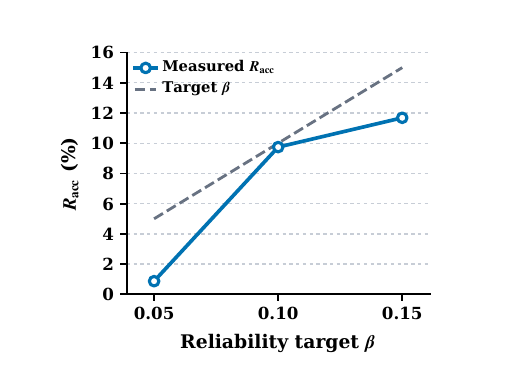}

        \vspace{1mm}
        {\footnotesize\bfseries (a) Accepted-output risk}
    \end{minipage}%
    \hspace{-0.01\textwidth}%
    \begin{minipage}[t]{0.34\textwidth}
        \centering
        \includegraphics[width=\linewidth]{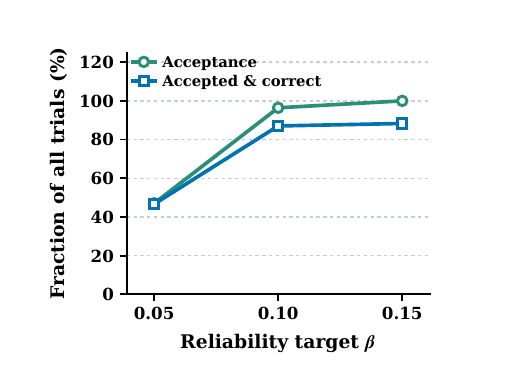}

        \vspace{1mm}
        {\footnotesize\bfseries (b) Output availability}
    \end{minipage}%
    \hspace{-0.01\textwidth}%
    \begin{minipage}[t]{0.34\textwidth}
        \centering
        \includegraphics[width=\linewidth]{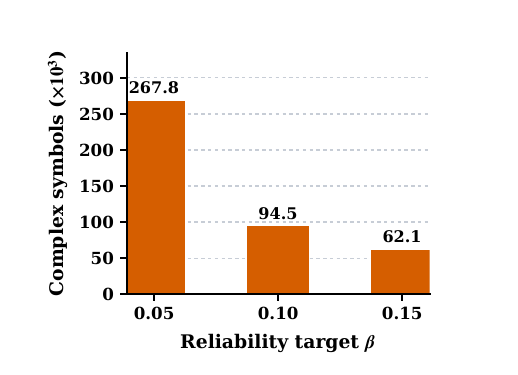}

        \vspace{1mm}
        {\footnotesize\bfseries (c) Communication cost}
    \end{minipage}

    \caption{Effect of the accepted-output risk target $\beta$
    on reliability, output availability, and communication cost.}
    
    \label{fig:beta_sensitivity}
\end{figure*}

\subsection{Controlled Analysis of Configuration Efficiency}
\label{subsec:controlled_analysis}

We evaluate a $7\times7$ $(\alpha,r)$ grid at three representative SNRs and further examine three representative configurations across all 11 SNR conditions. The symbol requirement ranges from $28{,}480$ at $(0.10,0.125)$ to $2{,}259{,}200$ at $(1,1)$, resulting in nearly an $80\times$ variation in communication cost.

As shown in Fig.~\ref{fig:controlled_configuration}, token-recovery MSE varies substantially across configurations and is generally more sensitive to $\alpha$ than to $r$. Increasing SNR or enlarging the transmission configuration generally improves token reconstruction, whereas top-1 accuracy remains relatively stable across most SNR conditions and configurations. Thus, the large increase in transmitted symbols can substantially improve representation recovery without producing a comparable improvement in task accuracy. This mismatch between reconstruction quality and task utility motivates SatToken to select a low-cost configuration that satisfies the prescribed output-reliability requirement, rather than simply transmitting a larger
representation.

\subsection{Finite Single-Slot Symbol Budget}
\label{subsec:symbol_budget}

With the reliability target fixed at $\beta=0.1$, we evaluate SatToken under per-slot budgets of $5\%$, $10\%$, $20\%$, $40\%$, and $100\%$
of the full-token symbol requirement $U_{\mathrm{full}}=U(1,1)$. Under complete re-encoding and retransmission, $Q$ limits the cumulative number of transmitted symbols within a slot, and a budget stop occurs when the remaining budget cannot accommodate another complete transmission.

As shown in Fig.~\ref{fig:symbol_budget}, $R_{\mathrm{acc}}$ remains below the $10\%$ target across all budgets, varying from $8.70\%$ to $9.93\%$. As the available budget increases, acceptance improves from $93.78\%$ to $96.89\%$, and the accepted-and-correct rate increases from $85.63\%$ to $87.28\%$, as more rejected outputs can undergo further refinement. Meanwhile, the mean cumulative transmission increases only from $67.3\times10^3$ to $118.6\times10^3$ complex symbols, while the budget-stop rate decreases from $6.22\%$ to $0.035\%$. Thus, although the available budget increases by $20\times$, the actual transmission grows by only $1.76\times$. The additional budget reduces budget-induced termination and improves output availability without a proportional increase in communication cost.

\subsection{Reliability--Communication Trade-off}
\label{subsec:beta_sensitivity}

We vary $\beta\in\{0.05,0.10,0.15\}$ to examine the trade-off among
output reliability, availability, and communication cost.
For each target, we recalibrate the acceptance threshold $\lambda_\beta$ and construct the corresponding configuration-risk table using the same calibration split.

As shown in Fig.~\ref{fig:beta_sensitivity}(a), the measured $R_{\rm acc}$ remains below the prescribed target for all three settings, with $0.87\%$, $9.74\%$, and $11.68\%$ at $\beta=0.05$, $0.10$, and $0.15$, respectively.
Relaxing the reliability target substantially improves output availability: the acceptance rate increases from $47.04\%$ to $96.43\%$
and then to $100\%$, while the accepted-and-correct rate increases from
$46.63\%$ to $87.03\%$ and $88.32\%$, as shown in Fig.~\ref{fig:beta_sensitivity}(b).

At the same time, Fig.~\ref{fig:beta_sensitivity}(c) shows that the mean cumulative transmission decreases from $267.77\times10^3$ complex symbols at $\beta=0.05$ to $94.53\times10^3$ at $\beta=0.10$ and $62.14\times10^3$ at $\beta=0.15$. These results show that $\beta$ controls the trade-off among reliability, availability, and communication cost: stricter targets lead to more conservative acceptance and higher communication cost, whereas looser targets improve output availability with lower transmission cost.

\begin{figure}[t]
    \centering
    \includegraphics[width=0.85\linewidth]
    {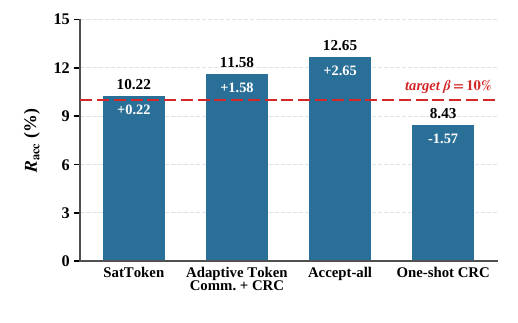}

    \vspace{-2mm}

    \includegraphics[width=0.85\linewidth]
    {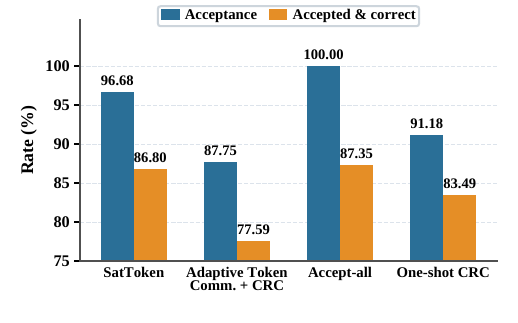}
    \caption{Robustness under an unexpected $8$ dB
    intra-slot SNR drop. The upper panel shows
    accepted-output risk, while the lower panel
    shows acceptance and accepted-and-correct rates.}
    
    \label{fig:intraslot_robustness}
\end{figure}

\subsection{Stress Test under Abrupt Intra-Slot SNR Mismatch}
\label{subsec:intraslot_robustness}

We further stress-test SatToken under an abrupt intra-slot channel change that violates the nominal quasi-static assumption. We select the initial configuration according to $\widehat{\gamma}$, then drop the channel SNR by $8$ dB within the same slot, creating a mismatch between the selected configuration and the realized channel condition. We compare SatToken with Adaptive Token + CRC, which employs the same CRC and feedback-guided retransmission mechanisms, as well as
\emph{Accept-all}, which reports the first-round output without CRC, and \emph{One-shot CRC}, which applies CRC-based acceptance without
subsequent refinement.

As shown in Fig.~\ref{fig:intraslot_robustness}, Accept-all yields $R_{\rm acc}=12.65\%$, while One-shot CRC reduces the risk to $8.43\%$ but lowers acceptance to $91.18\%$. Compared with Adaptive Token + CRC, SatToken reduces accepted-output risk from $11.58\%$ to $10.22\%$ and increases acceptance from $87.75\%$ to $96.68\%$. The accepted-and-correct rate also improves from $77.59\%$ to $86.80\%$. SatToken achieves these results with an average transmission cost of $105.57\times10^3$ complex
symbols and $1.179$ transmission rounds. Although its $R_{\rm acc}=10.22\%$ slightly exceeds the nominal $10\%$ target, SatToken maintains higher output availability and lower accepted-output
risk than Adaptive Token + CRC under the same channel mismatch.
These results demonstrate the effectiveness of SatToken's semantic token communication model in mitigating performance degradation under abrupt channel variations.

\section{Conclusion}
\label{sec:conclusion}

This paper presented SatToken, a task-oriented token 
communication framework that improves communication 
efficiency while supporting reliable downstream inference 
in LEO satellite--ground networks. SatToken integrates 
task-conditioned token prioritization and joint 
$\alpha$--$r$ adaptation with receiver-side reliability 
control and feedback-guided retransmission. Across 
11 SNR conditions, SatToken reduces cumulative transmission 
by $80.1\%$ on AID and $78.5\%$ on RSVQA-LR compared 
with Adaptive Token + CRC under the same reliability 
control and feedback mechanisms. Meanwhile, the observed 
accepted-output risks are reduced to $9.74\%$ and 
$9.66\%$, respectively, both below the prescribed risk 
target of $\beta=0.1$. Under a representative Landsat-8 
link, SatToken further reduces end-to-end latency by 
$7.2\%$ relative to full-token DJSCC without CRC. 
These results demonstrate the effectiveness of jointly 
adapting semantic transmission and controlling inference 
reliability under limited satellite communication resources.

This study focuses on task-oriented semantic transmission 
with reliability control based on offline calibration. 
The communication benefits of task-specific transmission 
depend on the number of queries associated with each image, 
while reliable inference under evolving channel conditions 
may require adaptive calibration. Future work will 
investigate semantic token reuse across multiple queries 
and adaptive reliability calibration under dynamic satellite 
channel conditions, together with practical validation 
using real satellite traces and onboard deployment.

\bibliographystyle{IEEEtran}

\bibliography{references}
\end{document}